\documentclass[conference]{IEEEtran}
\IEEEoverridecommandlockouts

\usepackage{cite}
\usepackage{amsmath,amssymb,amsfonts}
\usepackage{booktabs}
\usepackage{tabularx}
\usepackage{array}
\usepackage{graphicx}
\usepackage{textcomp}
\usepackage{xcolor}
\usepackage{url}

\newcolumntype{Y}{>{\raggedright\arraybackslash}X}

\begin{document}

\title{Operational UAV Wildfire Monitoring System over Cellular Networks: Deployment, Evaluation, and Evolution%
\thanks{The AI-DFS has indirectly received funding from the Smart Networks and Services Joint Undertaking (SNS JU) under the European Union's Horizon Europe research and innovation programme, via the 6G-PATH – Open Call \#2 issued and executed under the 6G-PATH project (Grant Agreement no. 101139172).}}

\author{
\IEEEauthorblockN{Panagiotis Kontopoulos}
\IEEEauthorblockA{National and Kapodistrian University of Athens\\
Greece}
\IEEEauthorblockA{TwinLogic Solutions\\
Greece\\
pkontopoulos@di.uoa.gr}
\and
\IEEEauthorblockN{Ilias Psychogios}
\IEEEauthorblockA{National and Kapodistrian University of Athens\\
Greece}
\IEEEauthorblockA{TwinLogic Solutions\\
Greece\\
i.psychogios@twinlogic.gr}}

\maketitle

\begin{abstract}
Wildfire monitoring for public protection and disaster relief (PPDR) combines aerial sensing, wireless transport, artificial intelligence (AI), event geolocation, and operator interaction in a single operational workflow. Advances in unmanned aerial vehicles (UAVs), computer vision, and cellular communications have enabled wide-area services that complement fixed cameras and ground teams. This paper presents TwinLogic's operational, cloud-centric UAV wildfire-monitoring solution and its planned evolution toward distributed processing through AI-DroneFireSense (AI-DFS) in the 6G-PATH project. The current platform operates over commercial 4G/5G networks and integrates optical and thermal sensing, live video processing, smoke/fire recognition, temporal event confirmation, map-based geolocation, and human decision support. Independent engineering evaluations characterize multi-UAV communication, incident-critical stream prioritization, centralized application response, and the potential of local processing. These measurements are used to interpret the capabilities and limitations of the real-world cloud deployment rather than being presented as 6G-PATH results. Building on this baseline, AI-DFS prepares a common containerized workflow for controlled testing across cloud, edge, and far-edge/user-equipment resources. The paper therefore links an existing PPDR service, supporting engineering evidence, and a future KPI/KVI validation path while keeping established results separate from ongoing project work.
\end{abstract}


\section{Introduction}
UAV-assisted wildfire surveillance has progressed from isolated image-analysis prototypes toward services that must cover large or inaccessible areas and deliver actionable information to civil-protection operators. Unmanned aerial vehicles (UAVs) support this transition through flexible optical, thermal, and geospatial observation \cite{Akhloufi2021Wildland}. Recent work has advanced aerial smoke and fire recognition, segmentation, lightweight inference, and vision-assisted geolocation \cite{Zhao2018Wildfire,Ghali2022Wildfire,Choutri2023Geolocation,Kumar2024Lightweight,Vazquez2026EdgeFriendly}.

Commercial cellular networks enable wide-area UAV video services without dedicated radio infrastructure, but coverage, mobility, uplink competition, and service continuity remain important constraints \cite{Mozaffari2019Tutorial,Zeng2019CellularUAV,3GPP36777}. Cloud processing provides centralized computing, service management, and fleet coordination, although response time also depends on video transport and cloud load. Edge computing and distributed inference have therefore been studied to reduce communication overhead and move selected processing closer to the source \cite{Shi2016Edge,Mao2017MEC,Zhou2019EdgeIntelligence,Ananthanarayanan2017Video,Teerapittayanon2017DDNN,Hung2018VideoEdge}. PPDR research further emphasizes resilient access and differentiated treatment of mission-critical traffic \cite{Neto2022PPDR,Volk2021PPDR,Barth2024PPDR,Foukas2017Slicing,Popovski2018URLLC}.

The contribution of this work lies in the operational integration and system-level characterization of UAV-based wildfire monitoring over commercial cellular networks, rather than in the development of individual detection or communication algorithms. Specifically, the paper makes three contributions: (1) it presents an operational cloud-based architecture integrating UAV video transmission, AI-assisted smoke and fire recognition, temporal event confirmation, telemetry-based geolocation, and operator decision support, (2) it examines the system's performance constraints using independent engineering evaluations of multi-UAV connectivity, traffic prioritization, cloud processing, and local-processing feasibility, highlighting the trade-offs between communication latency, processing location, and service responsiveness, and (3) it identifies the limitations of the current cloud-centric deployment and establishes a structured transition toward controlled cloud, edge, and far-edge validation within AI-DFS. The study therefore provides an operational reference architecture and engineering evidence for the design and evaluation of cellular-connected UAV wildfire-monitoring services.

\section{Related Work and Positioning}
UAVs have been widely studied for wildfire observation because they combine flexible aerial coverage with optical, thermal, and geospatial sensing \cite{Akhloufi2021Wildland}. AI methods have advanced aerial smoke and fire classification, detection, segmentation, lightweight inference, and vision-assisted geolocation \cite{Zhao2018Wildfire,Ghali2022Wildfire,Choutri2023Geolocation,Kumar2024Lightweight,Vazquez2026EdgeFriendly}. These studies establish the feasibility of UAV-based perception, but operational performance also depends on video transport, event confirmation, localization, and delivery of actionable information to human operators.

Cellular-connected UAVs benefit from wide-area infrastructure but face altitude-dependent propagation, interference, mobility, uplink competition, and service-continuity challenges \cite{Mozaffari2019Tutorial,Zeng2019CellularUAV,3GPP36777}. Network slicing and ultra-reliable low-latency communications (URLLC) provide relevant mechanisms for differentiated treatment of incident-critical traffic \cite{Foukas2017Slicing,Popovski2018URLLC}. Cloud analytics supports centralized computing and fleet coordination, while edge computing and distributed inference can reduce communication overhead by moving selected functions closer to the source \cite{Shi2016Edge,Mao2017MEC,Zhou2019EdgeIntelligence,Ananthanarayanan2017Video,Teerapittayanon2017DDNN,Hung2018VideoEdge}. PPDR research further emphasizes resilient connectivity and validation under operationally relevant conditions \cite{Neto2022PPDR,Volk2021PPDR,Barth2024PPDR}.

Existing research has extensively investigated UAV-based wildfire detection, cellular connectivity, and edge intelligence as individual technological components. However, translating these capabilities into an operational civil-protection service requires their integration into a continuous workflow, from aerial sensing and wireless transport to event confirmation, geolocation, and operator notification. This paper addresses this system-level perspective through an operational cloud deployment supported by independent communication and processing evaluations. Unlike studies introducing new detection algorithms or network mechanisms, the emphasis is on practical integration, observed performance constraints, and the requirements for subsequent distributed-processing validation.

\section{Current Cloud-Based Monitoring Solution}
\subsection{Video Processing and Event Confirmation}
Each UAV provides an optical or thermal video stream through the available commercial 4G/5G connection. In the current architecture, the stream terminates at a cloud server, where a media service receives the video and supplies frames to the vision-inference service. The inference output is overlaid on the video so that the operator receives an annotated stream containing the detected smoke/fire regions and their bounding boxes.


Frame-level predictions are not immediately promoted
to operational events. A detection component examines
the inference results over a five-second confirmation
window and generates an alert only when at least
90\% of the processed frames report a positive
detection.

The mechanism was evaluated using identical recorded
UAV video sequences with known ground-truth event
presence or absence. The same AI model, configuration,
and video inputs were used in both experiments,
with temporal confirmation enabled or disabled.
Comparison of the resulting alerts against ground
truth showed an approximately 70\% reduction in
false-positive alerts when temporal confirmation
was applied.

This application-level filtering mechanism improves
alert stability without modifying the underlying
neural-network architecture, at the cost of an
additional confirmation interval.

\subsection{Geolocation and Operator Output}


A confirmed event is converted into map information
using the UAV GPS position, gimbal orientation,
aircraft telemetry, and Copernicus terrain-elevation
data. The pilot points the camera toward the observed
target and initiates geolocation. The system estimates
the target coordinates without requiring a direct
LiDAR distance measurement.

Geolocation accuracy was evaluated over more than
50 flights per UAV platform, using DJI Matrice M30T
and DJI Mini 2 drones. Fixed reference targets with
known GPS coordinates provided ground truth.
Estimated coordinates were compared against the
corresponding reference positions to determine
geolocation errors at observation distances of
approximately 5--10~km.

The M30T achieved errors ranging from 20 to 300~m,
with a 95th-percentile error of 46.2~m. The Mini 2
exhibited errors of 200--600~m, with a 95th-percentile
error of 304.03~m. The M30T is currently employed
in operational monitoring, whereas the Mini 2 was
used during initial testing.

The estimated coordinates provide an approximate
incident location for initial situational awareness
and operator assessment rather than precision
target positioning.

\begin{figure*}[t]
    \centering
    \includegraphics[width=0.88\textwidth]{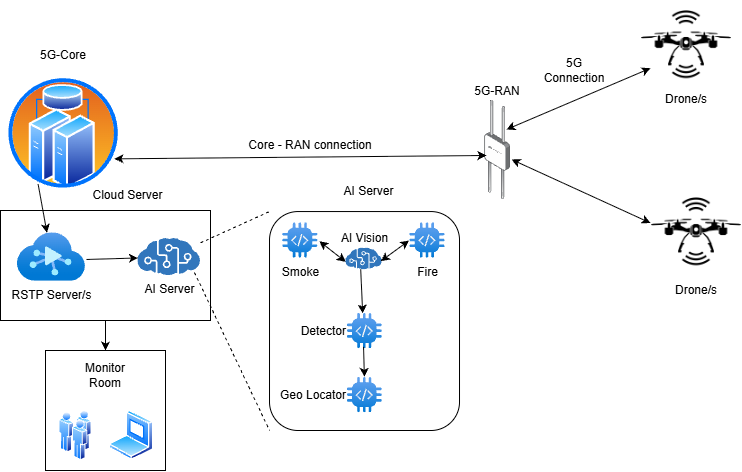}
    \caption{Logical topology of the current operational cloud workflow for the 5G access case. UAV video traverses the commercial radio access network and operator core to the TwinLogic cloud, where RTSP ingestion, AI vision, detection filtering, geolocation, and operator delivery are performed.}
    \label{fig:cloud-path}
\end{figure*}

The logical topology of the current cloud workflow is shown in
Fig.~\ref{fig:cloud-path}. The diagram represents the 5G access case;
when commercial 4G access is used, the cloud-side stream-ingestion,
inference, confirmation, geolocation, and operator workflow remains
unchanged.

\subsection{Operational Timing and Service Constraints}

The monitoring workflow involves distinct communication,
video-processing, event-confirmation, and geolocation
stages. Network communication latency refers to
one-way transmission between the UAV and the control
room over the 5G network, whereas video transport
latency represents delivery of the video stream
from the UAV to the processing infrastructure.

Initial detection latency describes the interval
between the relevant starting point of video
transmission or processing and the first positive
AI detection. In the centralized cloud configuration,
this measurement includes video transport and
cloud-side processing. In the local-processing
configuration, the reported interval begins
upon frame reception at the edge processing node.

Following the first positive detection, the system
applies a five-second temporal confirmation window,
requiring positive detections in at least 90\%
of the processed frames before generating an
operational alarm. The confirmation mechanism
is implemented in both cloud and local-processing
configurations but is excluded from the reported
initial detection latency measurements.

Event geolocation is performed through a separate
operator-assisted procedure. The pilot requires
approximately 5~s to identify the event and
initiate geolocation, after which the system
estimates the target coordinates. The overall
procedure has been reported to require approximately
15~s, including operator interaction.

These timing components are reported separately
because the available measurements do not establish
a single cumulative end-to-end response time
from UAV video acquisition to a confirmed,
geolocated operational alert.

\section{Supporting Engineering Evaluations}

The evaluations presented in this section were conducted
independently by TwinLogic using commercial 5G networks
and a laboratory testbed reproducing the measured
commercial-network characteristics. Commercial trials
employed DJI Matrice M30T UAVs and camera-equipped
Jetson Nano nodes, whose streaming characteristics
were found comparable under the evaluated conditions.
The laboratory testbed employed Jetson Nano nodes.
More than 30 commercial trials were performed using
5- and 10-minute sessions, while the laboratory
included 20 repetitions per duration. These
evaluations characterize multi-UAV communication,
cloud processing, and local-processing feasibility
independently of 6G-PATH.

\subsection{Multi-UAV Communication and Event Prioritization}

Four to six UAV nodes streamed simultaneously at
1080p and 30~fps, using approximately 6--8~Mb/s
per stream. Under optimized 5G+ slicing configurations,
aggregate uplink throughput of 25--40~Mb/s was
sustained, with one-way network-level transmission
latency between the UAV and control room ranging
from approximately 80 to 180~ms.

In a separate configuration, priority treatment
was pre-established for a selected UAV video
stream, independently of fire or smoke detection.
Under this configuration, the prioritized stream
achieved one-way network latency of approximately
40--60~ms, while non-prioritized streams could
experience increased latency of 250--300~ms.

These measurements represent network performance
with prioritization already enabled and do not
include the time required to establish or modify
the priority configuration. The results demonstrate
differentiated traffic treatment under contention,
rather than dynamic prioritization triggered by
fire detection.

Network traffic was captured using tcpdump and
analyzed using tshark. Laboratory experiments
were orchestrated through the ELCM platform,
with measurements exported as CSV files and
imported into InfluxDB. The reported latency
ranges represent observed minimum and maximum
values across the evaluated configurations.
The reported mean of trial-level 95th-percentile
latencies was 108.01~ms.

\subsection{Cloud-Path Timing Evaluation}

The centralized cloud evaluation employed an
NVIDIA RTX PRO 6000 Max-Q GPU with 96~GB of GPU
memory. Under experimental conditions, the cloud
configuration yielded an initial detection
latency of approximately 5.8--6.3~s, measured
from UAV video transmission to the first
positive AI detection.

The reported interval includes video transport
from the UAV to the cloud, approximately
1--2.5~s, and cloud-side processing, approximately
3--4~s. Cloud processing incorporates video
reception, encoding/decoding, and frame-level
AI inference. These component ranges characterize
the main sources of latency and are not
necessarily additive for individual measurements.

The five-second temporal confirmation mechanism,
requiring positive detections in at least 90\%
of processed frames, is applied after the initial
detection and is not included in the reported
5.8--6.3~s interval. Consequently, this value
represents initial detection latency rather
than the complete time required to generate
a confirmed operational alarm.

\subsection{Experimental Local-Processing Feasibility}

A separate engineering evaluation examined
video processing closer to the 5G access
network. The local-processing configuration
employed an AMD Ryzen Threadripper PRO 5975WX
CPU and an NVIDIA RTX A6000 GPU with 48~GB
of memory. Both cloud and local configurations
used the same AI model, inference settings,
and number of processed frames.

The local configuration reported an initial
detection latency of approximately 1.5--3.0~s,
measured from local frame reception to the
generation of the first positive inference
output. For video operating at 30~fps,
inference processing of 30 frames required
approximately 0.3--0.8~s.

The presentation delay between corresponding
raw and AI-annotated video frames at the control
room was below 1~s. Furthermore, filtering
before transmission reduced packet transmission
volume by approximately 60--85\%.

As in the cloud configuration, the five-second
temporal confirmation mechanism is applied
separately and is excluded from the reported
initial detection latency. Video transport
to the local processing node is also excluded
from the 1.5--3.0~s measurement. Therefore,
the reported cloud and local-processing values
characterize different measurement boundaries
and should not be interpreted as directly
equivalent end-to-end latency measurements.

These results demonstrate local-processing
feasibility under the evaluated configurations,
rather than a completed operational edge
deployment or a 6G-PATH result. Subsequent
AI-DFS validation will extend the evaluation
through consistent KPI measurements across
cloud, edge, and far-edge environments.

\begin{table}[t]
\caption{Independent TwinLogic Engineering Evidence}
\label{tab:evidence}
\centering
\scriptsize
\begin{tabularx}{\columnwidth}{@{}p{0.24\columnwidth}p{0.31\columnwidth}Y@{}}
\toprule
\textbf{Evidence} & \textbf{Configuration} & \textbf{Reported behavior} \\
\midrule
Concurrent video & 4--6 UAVs, 1080p/30 fps, 6--8 Mb/s each & 25--40 Mb/s aggregate, 80--180 ms per stream \\
Critical-stream priority & Preconfigured priority treatment for selected UAV stream - 5G URLLC & 40--60 ms prioritized, 250--300 ms non-prioritized \\
Cloud initial detection & UAV transmission to initial cloud inference result, confirmation excluded & 5.8--6.3 s average detection interval \\
Local-processing feasibility & Edge frame reception to initial inference result; transport and confirmation excluded & 1.5--3.0 s detection, 0.3--0.8 s inference for 30 frames \\
Video presentation offset & Corresponding raw and AI-annotated frames at control room & less that a second \\
Packet reduction & Filtering before synchronization & 60--85\% lower packet transmission volume \\
\bottomrule
\end{tabularx}
\end{table}

The values are engineering ranges. Run-level samples, repetition
counts, uncertainty statistics, parameter-level 5G+/URLLC settings,
timestamp instrumentation, and the exact packet-volume counter are not
available in the current record. These items will be recorded
consistently in the next validation stage.

\section{Operational Interpretation and 6G-PATH Validation}
\subsection{Translation to Commercial 4G/5G Operation}
TwinLogic's civil-protection operation includes 112 fixed and two mobile
monitoring posts, provides a 24-hour monitoring service, and is
associated with a fleet exceeding 100 UAVs. Commercial 4G/5G
connectivity enables this scale without dedicated radio infrastructure,
but the production service cannot assume the optimized conditions of
the engineering evaluations. Coverage, handovers, available uplink
resources, congestion, and service continuity vary with location,
altitude, operator, and time.

The cloud architecture remains valuable because it centralizes stream
management, model execution, alert logging, geolocation, map
visualization, and operator access. Its main limitation is the
dependence of the complete application workflow on the availability and
behavior of the upstream path. The controlled evaluations help explain
this dependency, while the real-life system remains cloud-centric.

\begin{figure*}[!t]
    \centering
    \includegraphics[width=0.82\textwidth]{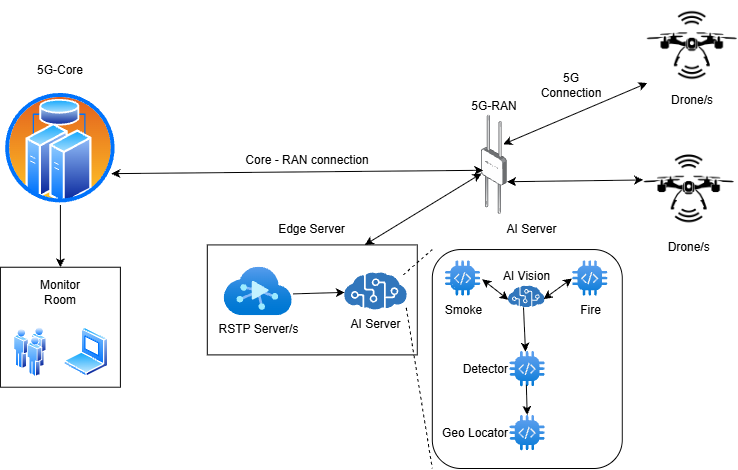}
    \caption{Proposed AI-DFS edge-assisted workflow for controlled
    validation within 6G-PATH. UAV video is processed at an edge
    server near the 5G access path, while selected outputs remain
    available to the centralized monitoring service. The figure
    represents a planned validation scenario rather than the current
    operational deployment.}
    \label{fig:edge-path}
\end{figure*}

The proposed edge-assisted path for the future validation stage is
shown in Fig.~\ref{fig:edge-path}.

\subsection{AI-DFS Future Validation}
AI-DFS extends the current application workflow into a common
containerized stack for controlled cloud, edge, and far-edge/user-
equipment execution within 6G-PATH
\cite{SixGPathAIDFS,SixGPathTechnicalAnnex}. The objective is to test
whether selected inference, confirmation, and filtering functions can
be moved closer to the source while centralized coordination,
geolocation, visualization, and operator services are preserved. These
are future validation configurations rather than components of the
current deployment.

The hardware used for the two cloud contexts must be distinguished. The
operational TwinLogic server uses an NVIDIA RTX PRO 6000 Max-Q with
96~GB, whereas the designated 6G-PATH cloud test server uses an NVIDIA
RTX 6000 Ada with 48~GB. The evaluation will therefore report the
hardware configuration for every run and will not attribute differences
solely to processing placement when the underlying accelerators differ.

The campaign will use identical video inputs, model versions,
confidence thresholds, and temporal-confirmation rules across
configurations. Measurements will separate stream transport, inference,
confirmation, synchronization, and alert-delivery time and will also
cover throughput, packet loss, jitter, detection quality, false-positive
behavior, resource use, availability, and concurrent-stream capacity.

The present paper reports the existing operational
deployment and independent engineering evaluations,
final performance results from the ongoing 6G-PATH
edge and far-edge validation are not included as there are ongoing.

%

\section{Conclusion}
This paper presents TwinLogic's operational cloud-based UAV wildfire-monitoring solution, the engineering evaluations used to interpret its communication and processing behavior, and the next validation step within 6G-PATH. The current service combines commercial cellular video transport, cloud inference, temporal event confirmation, geolocation, map-based output, and human decision support. The controlled measurements characterize multi-UAV communication, critical-stream prioritization, cloud application timing, and the feasibility of local processing without presenting the latter as an operational edge deployment. AI-DFS will provide the consistently instrumented cloud, edge, and far-edge testing required to evaluate future distribution of selected functions while preserving the existing operational platform. The principal contribution is the system-level characterization of an operational cellular-connected UAV monitoring workflow, connecting real-world deployment experience with engineering evidence on communication and processing constraints, while identifying the limitations that motivate future distributed execution.

\bibliographystyle{IEEEtran}
\bibliography{AI_DFS_FNWF2026_references}

\end{document}